\documentclass[a4paper,12pt]{article}

\usepackage[utf8]{inputenc}

\usepackage[margin=2.3cm]{geometry}

\usepackage{authblk}
\usepackage{amsmath,amssymb}
\usepackage{graphicx}
\usepackage{booktabs}
\usepackage{comment}
\usepackage{float}
\usepackage{xcolor}
\usepackage{lineno}
\usepackage{natbib}

\usepackage{hyperref}

\hypersetup{
    colorlinks=true,
    linkcolor=blue,
    filecolor=magenta,
    urlcolor=cyan,
    citecolor=blue
}

\DeclareMathOperator{\sech}{sech}

\newcommand{\myfigure}{}

\title{Solitary Waves in Gain-Managed Fibres with Engineered Nonlinearity: Temporal Compression, Spectral Evolution and Sensitivity}
\author[1,2]{Sunday O. Atuba}

\affil[1]{  \textit{ \small  School of Engineering, University of the West of England, Bristol United Kingdom}}

\affil[2]{  \textit{ \small  School of Engineering Mathematics and Technology, University of Bristol, Bristol United Kingdom}}

\affil{\small sunday.atuba@uwe.ac.uk}

\date{}

\begin{document}

\maketitle


\noindent{\Large\textbf{Abstract}}


\noindent \textcolor{black}{
This study investigates solitary-wave propagation in
gain-managed optical fibres with exponentially varying
nonlinearity and constant group-velocity dispersion.
Using an established integrability condition for the
variable-coefficient nonlinear Schr\"odinger equation,
exact analytical solutions are constructed for
exponentially increasing and decreasing nonlinearity,
together with their corresponding gain profiles.
The influence of initial chirp, dispersion and nonlinear
modulation on pulse amplitude, width and phase is
examined through detailed spatiotemporal and spectral
analyses. For the bright sech-type solitary wave,
the selected parameters produce approximately 12\%
temporal compression over a propagation distance of
$18.06~\mathrm{m}$, accompanied by peak-intensity
increases of approximately 49.1\% and 11.8\% for
the decreasing- and increasing-nonlinearity
configurations, respectively. Waveform sensitivity is quantitatively assessed under
a controlled 15\% field-amplitude perturbation and
35~dB additive white Gaussian noise (AWGN), using
peak-intensity deviations, full-width-at-half-maximum
(FWHM) deviations and normalised intensity-profile
errors. Statistical evaluation over 200 independent
noise realisations yields a mean normalised
intensity-profile error of approximately $0.009$
for both nonlinearity configurations, indicating
relatively small waveform deviations under the
prescribed noise conditions. The main contribution of this study is the integration of exact analytical solitary-wave solutions with detailed temporal and spectral analyses and quantitative assessments of waveform sensitivity to prescribed perturbations, thereby advancing the understanding of solitary-wave dynamics in gain-managed nonlinear optical fibres.}



\section{Introduction}

Optical fibre communications have been strongly shaped by the discovery and application of optical solitons, which are localised wave packets that preserve their shape during propagation due to a precise balance between group-velocity dispersion (GVD) and Kerr nonlinearity. Following the seminal prediction by Hasegawa and Tappert (1973) \citep{hasegawa1973transmission}, solitons were shown to exemplify how nonlinear effects, rather than degrading signals, can instead enable distortion-free transmission over long distances. The underlying mechanism is the Kerr effect, which describes the intensity-dependent modification of the refractive index and is present in a wide range of media, including solids, glasses, and gases \citep{dziedzic1981optical}.

Within optical fibres, temporal solitons emerge as exact or near-exact solutions of the nonlinear Schrödinger equation (NLSE), which models pulse propagation in single-mode fibres. The theoretical prediction of this process was experimentally confirmed by Mollenauer, Stolen, and Gordon (1980), who observed both fundamental and higher-order solitons in optical fibres \citep{mollenauer1980experimental}. Higher-order solitons, often interpreted as bound states or breathers of fundamental solitons, further reinforced the idea that nonlinearity can be harnessed constructively for communication purposes. This marked a major turning point in optical communications, demonstrating that soliton-based transmission can preserve pulse integrity, unlike conventional modulation formats that suffer from nonlinear impairments such as SPM and cross-phase modulation (XPM).

In real fibre systems, however, ideal soliton propagation is disrupted by a range of physical effects, including fibre attenuation, amplifier noise, and higher-order dispersive and nonlinear phenomena such as third-order dispersion and stimulated Raman scattering. In particular, amplified spontaneous emission leads to the Gordon–Haus timing jitter \citep{gordon1986random}, causing random temporal drift of solitons and degrading transmission performance. In wavelength-division multiplexed systems, additional distortions arise from inter-channel interactions such as XPM and four-wave mixing, which generate cross-talk and further limit system capacity \citep{agrawal2000nonlinear, wai1990radiations}. To mitigate these limitations, dispersion management (DM) was introduced, whereby fibre links alternate between segments of normal and anomalous dispersion to stabilise soliton-like propagation while controlling nonlinear phase accumulation \citep{smith1996enhanced, malomed2006soliton}. 


More recently, it has been shown that longitudinal tailoring of fibre parameters, such as gain, dispersion, and nonlinearity can further improve soliton robustness and enable controlled propagation of complex wave structures. For example, multi-soliton dynamics in tapered erbium-doped fibres under periodic amplification have been reported in \citep{mani2016dynamics}, while earlier work demonstrated low-distortion soliton transmission in periodically compensated lossy links \citep{1072858}. The evolution of chirped solitons in variable-coefficient, periodically amplified systems was investigated in \citep{zheng2012propagation}, and high-bit-rate transmission in combined dispersion- and gain-managed systems was explored in \citep{liao1999high}. Studies on inhomogeneous erbium-doped fibres have further shown controlled propagation of solitons under simultaneous dispersion and nonlinearity management \citep{mahalingam2009propagation}.

In parallel, the development of nonlinear Fourier transform techniques has extended soliton theory into a spectral framework, enabling information encoding directly in the nonlinear spectrum of optical signals \citep{turitsyn2017nonlinear}. These advances reinforce the view that nonlinear effects can be exploited as a resource rather than treated as a limitation. Additional studies have considered microstructured optical fibres with spatially varying nonlinearity, including exponential profiles along the propagation distance, and have analysed pulse generation using analytical techniques such as Hirota’s bilinear method \citep{atuba2016generation}. Related work has also investigated pulse-train generation in distributed fibre amplification systems with longitudinally varying gain while maintaining constant
dispersion and nonlinear coefficients
\citep{atuba2021pulse}. Recent investigations have further extended the theoretical understanding of solitary wave dynamics in optical fibres described by variable-coefficient nonlinear Schrödinger equations. Mani Rajan et al. \citep{rajan2026chirped} investigated chirped and chirp-free nonautonomous soliton propagation in multimode optical fibres using a four-component coupled NLSE. Through a similarity transformation, they established a compatibility condition linking dispersion, nonlinearity, and gain or loss, demonstrating how variations in these parameters can be employed to control soliton dynamics. Similarly, El-Shiekh and Gaballah \citep{el2025solitary} investigated solitary chirped pulses governed by a variable-coefficient cubic–quintic NLSE in nonuniformly managed systems. Their analysis produced several classes of nonlinear wave solutions, including bright and dark solitons, and examined the influence of spatially varying dispersion and Raman-related parameters on waveform evolution and stability. These studies emphasise the importance of coefficient management in controlling nonlinear pulse propagation. 


Recent advances in theoretical and computational modelling have also highlighted the importance of spatial inhomogeneity, nonlinear interactions, and coupled physical effects in determining wave propagation characteristics across different material systems. For example, fractional-order thermo-viscoelastic models have been employed to investigate Rayleigh wave propagation in functionally graded porous media, demonstrating the influence of material gradation, nonlocal interactions, and thermal relaxation on wave dispersion and attenuation \citep{khan2026fractional, khan2026global}. Similarly, a fractional-order Klein–Gordon framework incorporating nonlocal effects has been developed to describe coupled thermo-elasto-diffusive processes and wave propagation in porous materials \citep{sur2026fractional}. In semiconductor systems, photo-thermoelastic models incorporating electromagnetic interactions and thermal relaxation have provided further insight into the response of materials subjected to optical excitation \citep{salem2026spatiotemporal}. Advanced analytical approaches have also been applied to electromagneto-thermoelastic nanostructures, demonstrating how engineered material properties and nonlocal effects can influence their dynamical behaviour \citep{selvamani2026dynamic}. Although these studies address physical systems that differ from nonlinear optical fibres, they illustrate the broader significance of spatially dependent material properties and advanced mathematical modelling in understanding wave dynamics. Within nonlinear fibre optics, the corresponding challenge is to establish how longitudinal variations in the nonlinear response, combined with optical gain and dispersion, influence the existence, evolution, and robustness of solitary waves.

Previous investigations of variable-coefficient nonlinear
Schr\"odinger equations have established analytical
frameworks for describing optical wave propagation
under longitudinally varying dispersion, nonlinearity
and gain. However, further quantitative characterisation
of localised solitary-wave evolution is needed to
clarify the combined effects of chirp-dependent temporal
compression, engineered nonlinearity and prescribed
perturbations on pulse characteristics. In particular,
a detailed comparison of exponentially increasing and
decreasing nonlinear coefficients under constant
group-velocity dispersion (GVD), incorporating
temporal and spectral evolution alongside quantitative
waveform-sensitivity measures, provides an important
focus for further investigation. Ref.~\citep{atuba2026nonlinear} investigated
periodic-wave dynamics in distributed fibre
amplification systems using Jacobi elliptic
$\mathrm{cn}$-, $\mathrm{sn}$- and $\mathrm{dn}$-type
solutions. Although the robustness of these periodic
waveforms was examined under prescribed perturbations,
the assessment relied primarily on qualitative
inspection of their propagation profiles, without
detailed quantitative measures of waveform deviation.
Building on this earlier investigation, the present
study shifts the emphasis from periodic waves to
localised solitary waves in gain-managed optical
fibres with constant GVD and exponentially varying
nonlinearity. Two complementary configurations, corresponding to
exponentially increasing and decreasing nonlinear
coefficients, are considered. Using an established
integrability condition, the associated longitudinal
gain profiles are determined, and exact analytical
solutions for bright sech- and dark tanh-type solitary waves are constructed. The analysis examines
how dispersion, initial chirp, nonlinearity and gain
govern pulse amplitude, temporal width and phase,
with particular emphasis on chirp-induced temporal
compression and the distinct intensity evolution
associated with the two nonlinear configurations. Beyond the analytical solution construction, the study provides detailed computational evaluations
of spatiotemporal intensity distributions and frequency-domain
spectral evolution. Waveform sensitivity is
quantitatively assessed under a controlled 15\%
field-amplitude perturbation and 35~dB additive
white Gaussian noise (AWGN), using relative
peak-intensity deviations,
full-width-at-half-maximum (FWHM) deviations
and normalised intensity-profile errors.
The stochastic response is evaluated statistically
over 200 independent noise realisations, while
variations in the GVD parameter are examined to
characterise the sensitivity of the analytical
waveforms to dispersion changes.

Overall, the principal contribution of the present
work lies in combining exact analytical solitary-wave
solutions with detailed temporal and spectral
characterisation and quantitative waveform-sensitivity
analysis. This extends the earlier investigation
of Jacobi elliptic periodic waves in gain-managed
optical systems and provides a more comprehensive
understanding of localised solitary-wave behaviour
under longitudinally engineered nonlinearity.


\section{Solitary Wave Solutions}
\noindent The analysis begins with the general form of the
inhomogeneous nonlinear Schr\"odinger equation (NLSE),
which governs the evolution of the optical envelope
field $A$ in fibres with spatially varying linear
and nonlinear properties. In its full form, the NLSE incorporates position-dependent coefficients for the GVD, $p(z)$, the nonlinearity, $q(z)$, and the gain or loss, $g(z)$, along the propagation distance $z$, as presented in Eq.~(\ref{CGL}),

\begin{equation}
\label{CGL}
i\frac{\partial{A}}{\partial{z}}+p(z)\frac{\partial^2{A}}{\partial{t}^2}+q(z)|A|^{2}A+ig(z){A}=0.
\end{equation}

\noindent where $t$ denotes the standard reduced-time coordinate \cite{kruglov2003exact}. Eq.~(\ref{CGL}) is subsequently simplified by assuming a constant GVD coefficient, $p$, while retaining the longitudinal dependence of the nonlinear
coefficient, $q(z)$:

\begin{equation}
\label{CGL2}
i\frac{\partial{A}}{\partial{z}}+p\frac{\partial^2{A}}{\partial{t}^2}+q(z)|A|^{2}A+ig(z){A}=0.
\end{equation}

\noindent The studies reported in Ref.~\cite{kruglov2003exact, kruglov2005exact} show that Eq.~(\ref{CGL}) admits exact analytical solutions. The central idea is that a suitable similarity transformation can map the original inhomogeneous equation onto the standard integrable NLSE with constant coefficients, thereby enabling the use of its wide range of known exact solutions \cite{kengne2021spatiotemporal}.
\noindent In the integrable case, exact wave solutions of Eq.~(\ref{CGL}) are sought in the form

\begin{equation}
A(z,t)=U(z,t)\exp[i \phi(z,t)],
\label{self}
\end{equation}

\noindent the real-valued amplitude is given by
\begin{equation}
U(z,t)=\frac{1}{\sqrt{1+c_{0}D(z)}}M\left[\frac{t-t_c}{1+c_{0}D(z)}\right]\exp\left(G(z)\right).
\label{realM}
\end{equation}
and the corresponding quadratic phase is
\begin{equation}
\phi(z,t)=a(z)+c(z)(t-t_c)^2
\label{temppo}
\end{equation}

\noindent This phase profile indicates that the pulse can exhibit a linear chirp. Within this ansatz, the parameters $t_c$, $D(z)$, and $G(z)$ denote, respectively, the temporal position of the pulse centre, the accumulated GVD, and the cumulative gain along the propagation distance, $viz.$


\begin{equation}
D(z)=4\int_0^zp(z')dz'
\label{dz}
\end{equation}

\begin{equation}
G(z)=-\int_0^zg(z')dz'.
\label{TT}
\end{equation}

\noindent The functions $a(z)$ and $c(z)$ in Eqs.~\ref{23} and~\ref{gammm} describe the evolution of the overall phase and the linear chirp of the pulse:

\begin{equation}
a(z)=a_0+\lambda\int_0^z\frac{p(z')dz'}{[1+c_0D(z')]^2}
\label{23}
\end{equation}

\begin{equation}
c(z)=\frac{c_0}{1+c_0D(z)}
\label{gammm}
\end{equation}

\noindent In these relations, $c_{0}$ denotes the initial chirp parameter at the fibre input, while $a_{0}$ and $\lambda$ are constants. The function $M$ in Eq.~\ref{realM}, which defines the pulse envelope, is determined by the specific spatial profile of the nonlinearity coefficient $q(z)$ in Eq.~\ref{CGL}. In this study, solitary-wave solutions are constructed
using hyperbolic functions, yielding distinct families
of nonlinear waveforms. The applicability of the self-similar transformation to the inhomogeneous NLSE is governed by the integrability condition, which guarantees that the pulse preserves its characteristic shape while its amplitude and phase evolve in a controlled manner.
 
\begin{equation}
g(z)=\frac{2c_0p(z)}{[1+c_0D(z)]}-\frac{1}{2}\left[\frac{q(z)}{p(z)}\right]\frac{d}{dz}\left(\frac{p(z)}{q(z)}\right)
\label{condition}
\end{equation}
 Thus, Eq.~(\ref{condition}) establishes the
integrability condition linking the prescribed
fibre parameters to the mathematical framework
governing exact solitary-wave propagation. Accordingly, two configurations are considered,
characterised by the following nonlinearity and
gain modulation profiles in Eq.~\ref{CGL},
while the group-velocity dispersion (GVD)
coefficient, $p$, remains constant:


case 1

\begin{equation}
q(z)=q_0\exp(-2\gamma z),\  \ g(z)=\frac{2c_0p}{1+4c_0pz} -\gamma ,
\label{condition1}
\end{equation}

 and case 2,
 
 \begin{equation}
q(z)=q_0\exp(2\gamma z),\ \  g(z)=\frac{2c_0p}{1+4c_0pz} + \gamma ,
\label{condition2}
\end{equation}

\noindent Here, $\gamma$ denotes a real-valued parameter,
and both configurations defined by
Eqs.~(\ref{condition1}) and~(\ref{condition2})
satisfy the integrability condition in
Eq.~(\ref{condition}). Accordingly, the phase
and chirp parameters, $a(z)$ and $c(z)$,
introduced in Eqs.~(\ref{23}) and~(\ref{gammm}),
respectively, are expressed as follows:
\begin{equation}
a(z)=a_0+ \lambda\left[\frac{pz}{1+4c_0 pz} \right]
\label{phaf}
\end{equation}
\begin{equation}
c(z)=\frac{c_0}{1+4c_0pz}
\label{phafc1}
\end{equation}

\noindent The separation constant $\lambda$ takes the
values $1/t_0^2$ and $-2/t_0^2$ for the
bright sech- and dark tanh-type solutions,
respectively.

\noindent For $pq_0>0$, the bright sech-type solitary-wave solution is expressed as

\begin{equation}
U(z,t)=A_c(z)\sech\left(\frac{t-t_c}{W(z)}  \right),
\label{ampli12}
\end{equation}

\noindent For $pq_0<0$, the dark (kink-type) solitary-wave
solution is expressed in terms of the hyperbolic
tangent function as
\begin{equation}
U(z,t)=A_c(z)\tanh\left(\frac{t-t_c}{W(z)}  \right).
\label{ampli14}
\end{equation}

\noindent 
\noindent Here, $A_c(z)$ denotes the peak amplitude
of the bright sech-type wave or the background
amplitude of the dark tanh-type wave, while
$t_0$ is the initial temporal-width parameter.
For the dark tanh-type solitary wave, $U(z,t)$
denotes the signed real envelope, whereas
$|U(z,t)|$ represents its non-negative
amplitude magnitude. The sign change across
the pulse centre corresponds to a phase
difference of $\pi$ between the two
asymptotic backgrounds.

  
\begin{equation}
W(z)=t_0(1+4c_0pz).  
\label{wiw1}
\end{equation}
Equation~\ref{wiw1} shows that, for constant GVD, the rate of temporal-width variation is given by $(dW/dz=4c_0pt_0)$. Hence, the pulse undergoes temporal compression for $(c_0p<0)$, broadening for $(c_0p>0)$, and maintains a constant width when $(c_0=0)$, provided that the width-scaling factor $(1+4c_0pz)$ remains positive. This behaviour is independent of the sign of the exponential nonlinearity variation in the two configurations considered. The phase profile in Eq.~\ref{temppo} is quadratic in the reduced-time coordinate, giving rise to a linear instantaneous-frequency chirp. As shown by Eq.~\ref{phafc1}, the chirp coefficient evolves with propagation distance, although the linear temporal dependence of the chirp is preserved. Furthermore, Eqs.~\ref{phafc1} and ~\ref{wiw1} establish the relation $c(z)W(z)=c_0t_0$, indicating that temporal compression or broadening is accompanied by a corresponding change in the magnitude of the chirp coefficient.

\noindent The amplitudes for the two cases, which are defined above, are:

\noindent For Case 1, the real amplitude factor is
\begin{equation}
A_c(z)=
\frac{e^{\gamma z}}{t_0(1+4c_0pz)}
\sqrt{\left|\frac{2p}{q_0}\right|},
\label{ampli22a}
\end{equation}
while for Case 2,
\begin{equation}
A_c(z)=
\frac{e^{-\gamma z}}{t_0(1+4c_0pz)}
\sqrt{\left|\frac{2p}{q_0}\right|}.
\label{ampli22b}
\end{equation}

\noindent For the bright sech-type solution, the amplitude
factor contains $\sqrt{2p/q_0}$, with $pq_0>0$.
For the dark tanh-type solution, the corresponding
real amplitude factor is $\sqrt{-2p/q_0}$,
with $pq_0<0$. Combining the preceding expressions yields
the complete bright sech- and dark tanh-type
solitary-wave solutions for the two nonlinear
configurations. The solutions associated with
exponentially decreasing and increasing
nonlinearity are denoted by $A_1$ and $A_2$,
respectively, with both hyperbolic waveform
families considered in each configuration.

\begin{itemize}

\item case 1: The exponentially decreasing nonlinearity,

\begin{equation}
\begin{split}
A_1(z,t)=e^{\gamma z}\sqrt{\frac{2p}{q_0}}\frac{1}{t_0(1+4c_0pz)}&\sech\left(\frac{t-t_c}{t_0(1+4c_0pz)}  \right)   \times \\
&\exp\left\{ia_0+ \left(\frac{i}{t_0^2}\right)\left[\frac{pz}{1+4c_0 pz}   \right]+ \frac{i c_0 (t-t_c)^2}{1+4c_0pz}\right\}
\label{sech}
\end{split}
\end{equation}
\begin{equation}
\begin{split}
A_1(z,t)=e^{\gamma z}\sqrt{\left|\frac{2p}{q_0}\right|}\frac{1}{t_0(1+4c_0pz)}&\tanh\left(\frac{t-t_c}{t_0(1+4c_0pz)}  \right)   \times \\
&\exp\left\{ia_0- \left(\frac{2i}{t_0^2}\right)\left[\frac{pz}{1+4c_0 pz} \right]+ \frac{i c_0 (t-t_c)^2}{1+4c_0pz}\right\}
\label{tanh}
\end{split}
\end{equation}

\end{itemize}

\begin{itemize}
\item case 2: The exponentially increasing nonlinearity,

\begin{equation}
A_2(z,t)=e^{-2\gamma z} A_1(z,t) .
\label{A2}
\end{equation}
\end{itemize}


\begin{figure}[H]
\myfigure
\centering
\includegraphics[width=14cm]{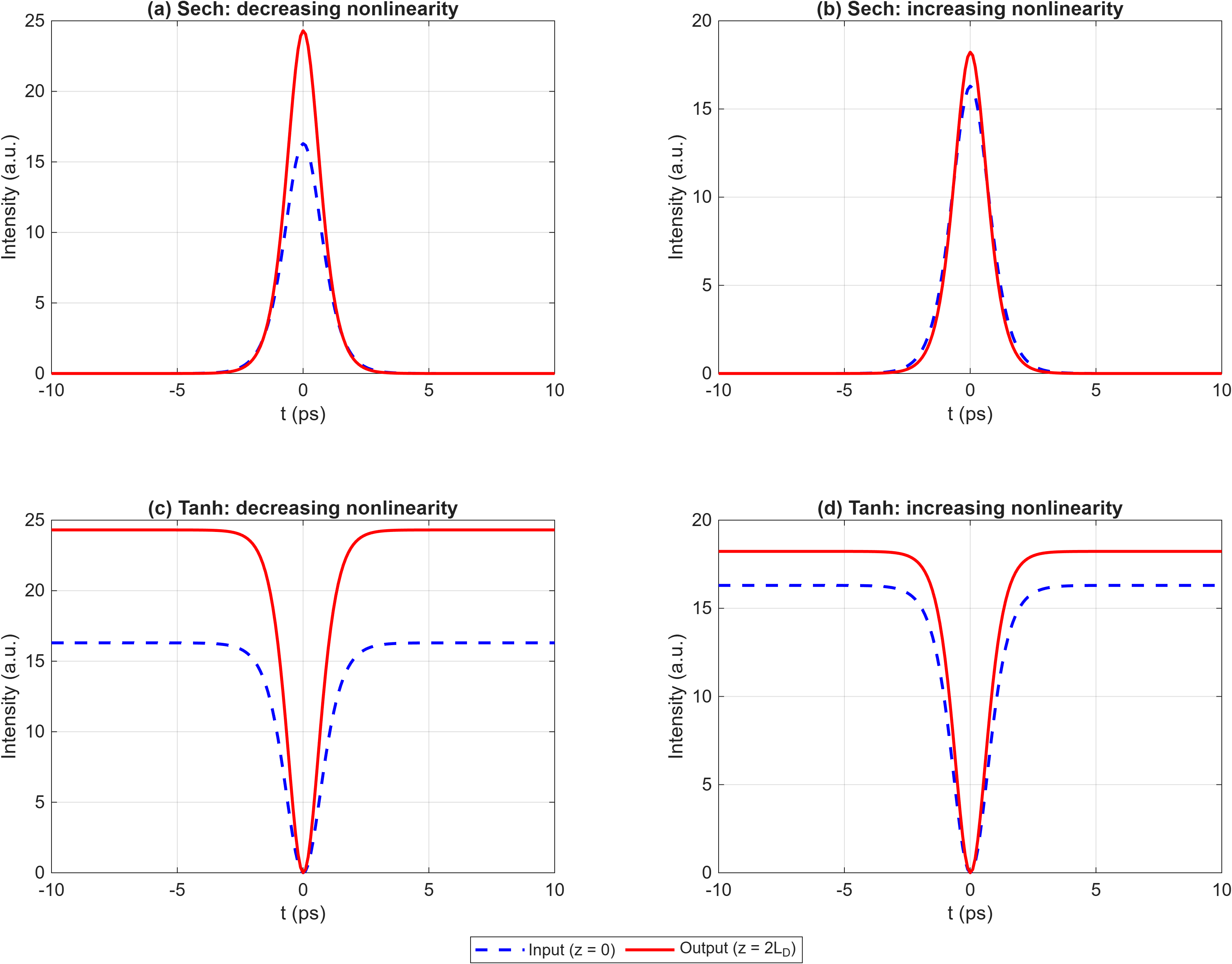}
\caption{Intensity profiles of the initial (dashed lines) and
output (solid lines) sech- and tanh-type solitary waves for
exponentially decreasing and increasing nonlinearity.
Panels (a) and (b) show the sech-type solitary waves for
Case 1 (decreasing nonlinearity) and Case 2 (increasing
nonlinearity), respectively, while panels (c) and (d)
present the corresponding tanh-type solitary waves.
The solutions are given by Eqs.~(\ref{sech}) and
(\ref{tanh}), with the corresponding exponential
modulation factors for the two cases.
The physical parameters are
$p=+0.0553713~\mathrm{ps^2/m}$ and $c_0=-0.03~\mathrm{ps^{-2}}$ for the sech-type wave,
$p=-0.0553713~\mathrm{ps^2/m}$ and $c_0=0.03~\mathrm{ps^{-2}}$ for the tanh-type wave,
$q_0=0.006794~\mathrm{W^{-1}m^{-1}}$,
$t_0=1~\mathrm{ps}$,
$t_c=0.01~\mathrm{ps}$,
$a_0=0.03$,
$L_{\mathrm{D}}=9.03~\mathrm{m}$,
$\gamma=0.00398355~\mathrm{m^{-1}}$,
and the output propagation distance is
$z=2L_{\mathrm{D}}$.}
\label{case1case2}
\end{figure}

\noindent Figure \ref{case1case2} illustrates the evolution of the solitary-wave intensity profiles for exponentially decreasing and increasing nonlinearity, respectively. Although the pulse intensity undergoes appreciable changes during propagation, the temporal width exhibits a comparatively modest variation for the parameters considered. According to Eq.~(\ref{wiw1}), the pulse width evolution is governed by the combined effects of the constant GVD coefficient and the initial chirp parameter. In particular, the pulse undergoes temporal compression when $(c_0p<0)$ and broadening when $(c_0p>0)$, provided the width-scaling factor remains positive. For the parameters employed in these figures, the analytical expression predicts approximately 12\% temporal compression over the propagation distance $(z=2L_D)$. Furthermore, the exponential variation of the nonlinear coefficient does not explicitly alter the width-scaling relation, but influences the pulse amplitude through the associated gain and nonlinearity profiles. Thus, the results demonstrate that controlled pulse-amplitude evolution can coexist with chirp-dependent temporal reshaping in gain-managed optical fibres. Although the decreasing-nonlinearity configuration
exhibits a greater increase in peak intensity,
both nonlinear configurations undergo identical
temporal compression for the same dispersion and
initial chirp parameters. This follows from the
chirp-dependent width-scaling factor
$W(z)=t_0(1+4c_0pz)$, which is independent of
the exponential nonlinear modulation parameter.
The difference in peak-intensity evolution arises
from the distinct exponential amplitude factors
associated with the corresponding gain profiles,
rather than from different compression rates.
Consequently, the greater peak-intensity enhancement
observed in the decreasing-nonlinearity case
should not be interpreted as stronger temporal
compression.

As is well known \citep{agrawal2000nonlinear}, the nonlinearity coefficient in optical fibres is defined as

\begin{equation}
q= \frac{2\pi n_2}{\lambda_0 A_\textrm{eff}}
\label{aeff}
\end{equation}
where $n_2$ is the nonlinear refractive index coefficient (m$^2$W$^{-1}$), $\lambda_0$ is the wavelength (measured in m), and A$_\textrm{eff}$ is the effective modal area  (measured in m$^2$). 

Equation~(\ref{aeff}) highlights that the prescribed longitudinal variation of the fibre nonlinearity assumed in Eqs.~(\ref{condition1}) and (\ref{condition2}) can be realised through an appropriate design of the effective modal area. The longitudinal variation of the nonlinear coefficient
may be physically interpreted in terms of changes in
the effective modal area of a suitably designed optical
fibre. An exponentially increasing nonlinearity profile
may be approached through gradual fibre tapering,
where a reduction in core diameter can decrease the
effective modal area and enhance the nonlinear
interaction, provided that appropriate mode confinement
is maintained. Conversely, an exponentially decreasing
nonlinearity profile may be achieved by progressively
increasing the effective modal area, for example,
through suitable modification of the fibre geometry
or controlled expansion of the guided optical mode.
These configurations offer a means of tailoring the
spatial distribution of nonlinear interactions along
the propagation direction. For the adopted modulation parameter
$\gamma=0.00398355~\mathrm{m}^{-1}$, the prescribed
exponential profiles correspond to relatively modest
longitudinal variations over the maximum propagation
distance $z_{\max}=2L_D=18.06~\mathrm{m}$. Specifically,
\begin{equation}
\frac{q(z_{\max})}{q_0}
=e^{\pm 2\gamma z_{\max}}
=e^{\pm 0.1439},
\end{equation}
giving an approximately 15.5\% increase in the
nonlinear coefficient for Case 2 and a 13.4\%
decrease for Case 1. The corresponding changes in effective modal area
may be estimated from Eq.~\ref{aeff}. Assuming that
the nonlinear refractive index $n_2$ and operating
wavelength remain approximately constant,
$q(z)\propto A_{\mathrm{eff}}^{-1}(z)$.
For the increasing-nonlinearity configuration,
$q(z)=q_0e^{2\gamma z}$, this gives
\begin{equation}
A_{\mathrm{eff}}(z)
=A_{\mathrm{eff}}(0)e^{-2\gamma z},
\end{equation}
corresponding to an approximately 13.4\% reduction
in effective modal area at $z=z_{\max}$.
Under the approximate scaling
$A_{\mathrm{eff}}\propto r_{\mathrm{eff}}^2$,
the associated effective modal radius decreases by
approximately 6.9\%. Conversely, for the
decreasing-nonlinearity configuration,
$q(z)=q_0e^{-2\gamma z}$, the effective modal area
increases by approximately 15.5\%, corresponding
to a 7.5\% increase in effective modal radius. From an application perspective, an increasing
nonlinearity profile may strengthen nonlinear
interactions towards the fibre output, whereas
a decreasing profile concentrates relatively
stronger nonlinear coupling towards the input.
When combined with suitable gain management,
the latter configuration may be advantageous
for applications requiring initial spectral
shaping or nonlinear phase control while
limiting nonlinear interactions at later
propagation distances. More generally,
engineering the longitudinal nonlinearity
provides a potential means of balancing
nonlinear interaction strength, pulse shaping
and spectral evolution. However, improvements
in coherence preservation or noise suppression
cannot be inferred from the nonlinear profile
alone and would require additional system-level
assessment.
The estimated changes in effective modal area
are consistent with the possibility of gradual
tapering, but they do not directly determine
the required physical core dimensions.
Furthermore, the modulation parameter $\gamma$
alone cannot establish negligible confinement
loss or adiabatic mode evolution, since these
properties depend on the specific fibre
geometry, operating wavelength and taper
profile. Although fibre designs with
longitudinally varying dispersion and
nonlinearity have been investigated, the
simultaneous maintenance of the prescribed
nonlinearity profile and constant GVD must
be verified for any proposed implementation.
The adopted nonlinear modulation parameter,
$\gamma=0.00398355~\mathrm{m}^{-1}$, is taken
from the earlier investigation of tapered
photonic crystal fibres by Atuba
et al.~\citep{atuba2016generation}, in which
exponentially varying nonlinear and dispersion
profiles were examined through waveguide-design
considerations. Thus, the selected value has
a documented basis in a previously investigated
fibre configuration rather than being an
arbitrary modelling assumption. Nevertheless,
since the present study assumes constant GVD
and different integrability-compatible gain
profiles, further waveguide-specific analysis
would be required to establish the practical
realisability and confinement-loss characteristics
of the proposed configurations.

In practical optical fibre systems, longitudinal gain
management may compensate for propagation losses
and influence nonlinear pulse evolution. Distributed
Raman amplification, for example, offers a potential
means of tailoring optical gain through appropriate
selection of the pump configuration
\citep{headley2005raman}. Such an approach may be
relevant to fibres with engineered nonlinearity,
where coordinated control of dispersion,
nonlinearity and gain is required. However, realising the specific gain profiles prescribed by Eqs.~(\ref{condition1}) and (\ref{condition2}) would require further consideration of the amplification scheme and fibre-design parameters.

\section{Computational Assessment of Solitary-Wave Sensitivity to Perturbations}

\begin{figure}[H]
\myfigure
\centering
\includegraphics[width=12cm]{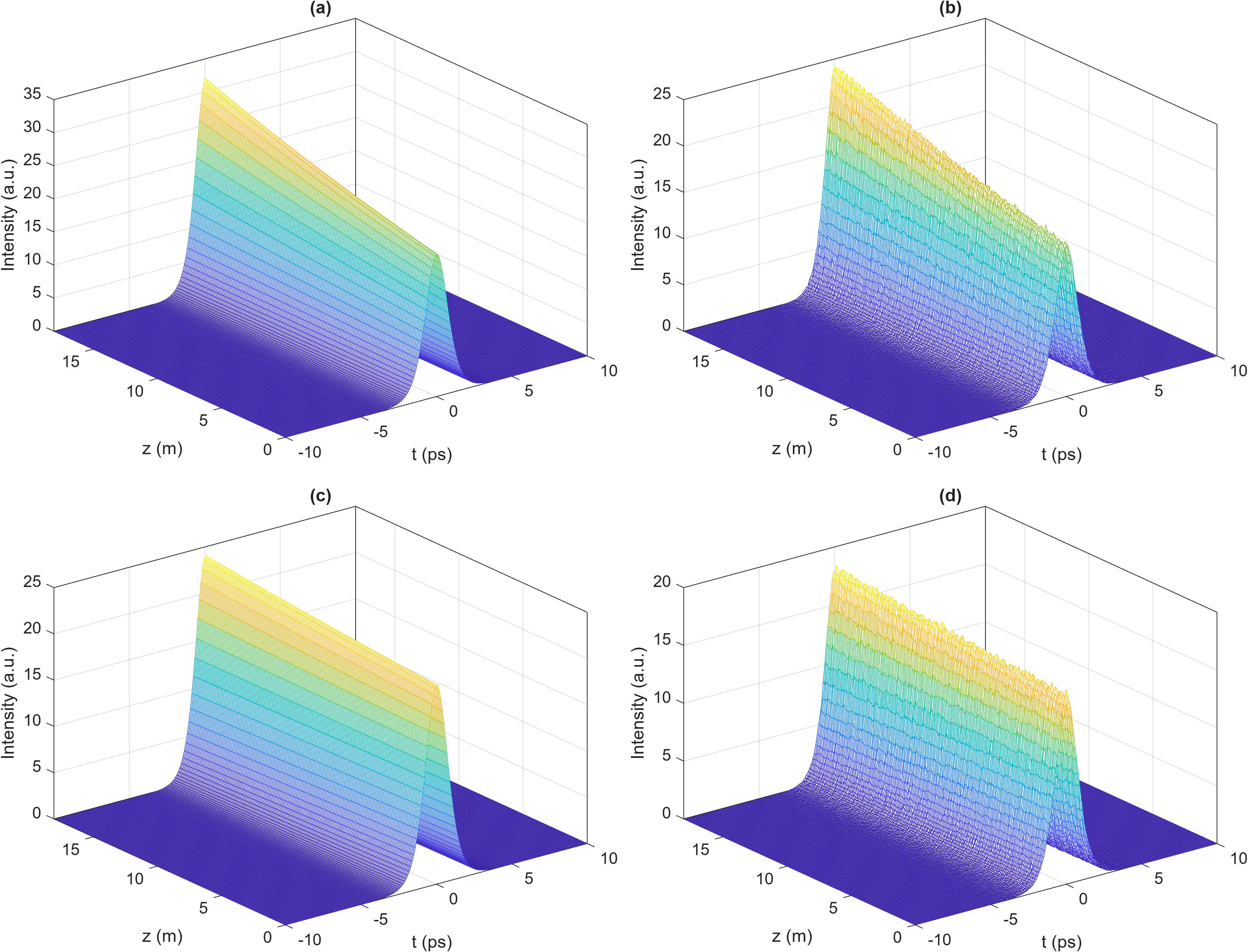}
\caption{Three-dimensional intensity distributions of sech-type
solitary waves subjected to prescribed perturbations under
exponentially decreasing and increasing nonlinearity. 
The perturbations are applied directly to the
analytical waveforms at the evaluated propagation
distances.
Panels (a) and (b) correspond to Case 1, with
$q(z)=q_0e^{-2\gamma z}$, showing a controlled 15\% increase
in field amplitude and the addition of 35~dB additive white
Gaussian noise (AWGN), respectively. Panels (c) and (d)
present the corresponding perturbations for Case 2, with
$q(z)=q_0e^{2\gamma z}$. The physical parameters are
$p=0.0553713~\mathrm{ps^2/m}$,
$q_0=0.006794~\mathrm{W^{-1}m^{-1}}$,
$t_0=1~\mathrm{ps}$,
$t_c=0.01~\mathrm{ps}$,
$c_0=-0.03~\mathrm{ps^{-2}}$,
$L_{\mathrm{D}}=9.03~\mathrm{m}$, and
$\gamma=0.00398355~\mathrm{m^{-1}}$.
The intensity profiles are evaluated over
$0\leq z\leq 2L_{\mathrm{D}}$.}
\label{Sech_Stability_1&2}
\end{figure}

The sensitivity of solitary-wave profiles to prescribed perturbations provides useful insight into their waveform characteristics. Accordingly,
the analytical sech-type solutions are examined under two perturbation scenarios: a controlled 15\% field-amplitude increase and 35~dB additive
white Gaussian noise (AWGN). 
In the amplitude-perturbation scenario, the
analytical field is uniformly scaled by a factor
of 1.15 at each propagation distance. This
modification preserves the temporal profile
while increasing its intensity by 32.25\%.
In the noise-perturbation scenario, independently
generated AWGN is added to the analytical field at each propagation distance. The resulting intensity distributions are presented in Fig.~\ref{Sech_Stability_1&2}. These evaluations characterise the sensitivity of the prescribed analytical waveforms to amplitude scaling and stochastic disturbances, rather than the dynamical propagation of perturbed initial conditions.

\begin{figure}[H]
\myfigure
\centering
\includegraphics[width=0.65\linewidth]{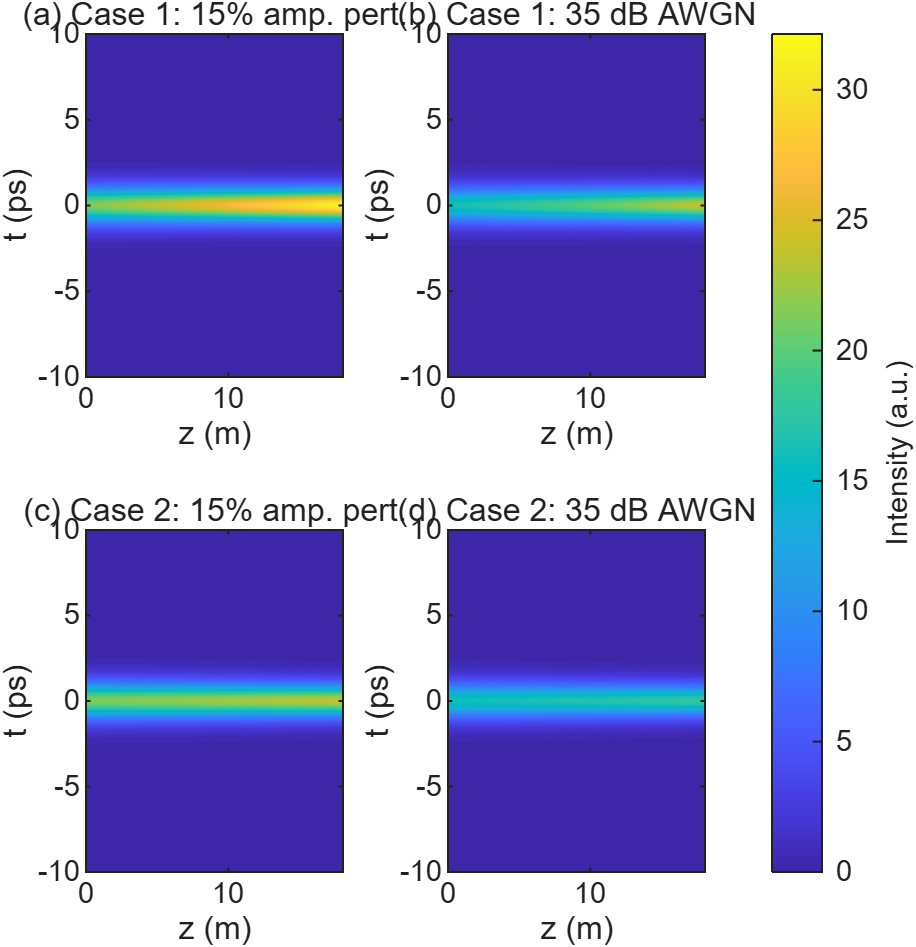}
\caption{Two-dimensional intensity contour plots of sech-type
solitary waves subjected to prescribed perturbations under
exponentially decreasing and increasing nonlinearity.
Panels (a) and (b) correspond to Case 1,
$q(z)=q_0\exp(-2\gamma z)$, showing a controlled 15\%
increase in field amplitude and 35~dB additive white
Gaussian noise (AWGN), respectively. Panels (c) and (d)
show the corresponding perturbations for Case 2,
$q(z)=q_0\exp(2\gamma z)$.
The physical parameters are
$p=0.0553713~\mathrm{ps^2/m}$,
$q_0=0.006794~\mathrm{W^{-1}m^{-1}}$,
$t_0=1~\mathrm{ps}$,
$t_c=0.01~\mathrm{ps}$,
$c_0=-0.03~\mathrm{ps^{-2}}$,
$L_{\mathrm{D}}=9.03~\mathrm{m}$, and
$\gamma=0.00398355~\mathrm{m^{-1}}$.
The profiles are evaluated over
$0\leq z\leq 2L_{\mathrm{D}}$, using a common
intensity colour scale for comparison.}
\label{fig:sech_contour}
\end{figure}

The two-dimensional intensity contour plots illustrate the response of sech-type solitary waves to prescribed perturbations under exponentially decreasing and increasing nonlinearity, as shown in
Fig.~\ref{fig:sech_contour}. Panels (a) and (b) correspond to Case 1, whereas panels (c) and (d) represent Case 2.
In both configurations, the controlled 15\% increase in field amplitude produces a corresponding 32.25\% increase in intensity
while preserving the temporal profile and its characteristic
sech-shaped localisation. The profiles also exhibit progressive
temporal compression, consistent with the analytical width relation
$W(z)=t_0(1+4c_0pz)$, since $c_0p<0$. Under the 35~dB additive white Gaussian noise (AWGN) perturbation,
local intensity fluctuations are introduced, although the
underlying localised pulse structure remains visually
distinguishable throughout the investigated propagation interval.
The decreasing- and increasing-nonlinearity configurations exhibit
different intensity evolutions owing to their respective
exponential amplitude factors. These observations indicate that the analytical intensity profiles retain their characteristic spatiotemporal localisation under the
prescribed perturbations.

\begin{figure}[H]
\myfigure
\centering
\includegraphics[width=0.65\linewidth]
{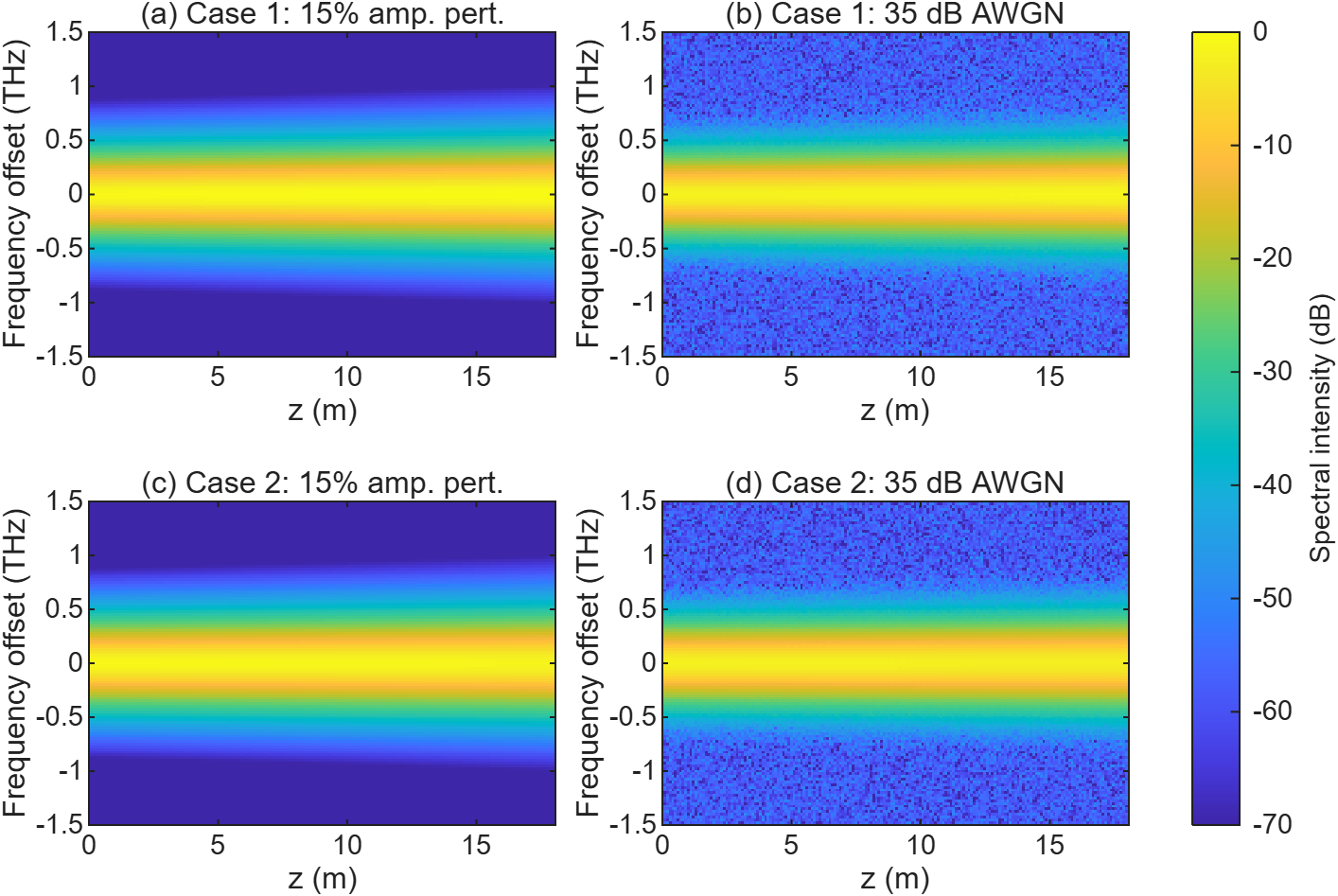}
\caption{Two-dimensional spectral evolution maps of sech-type
solitary waves subjected to prescribed perturbations under
exponentially decreasing and increasing nonlinearity.
Panels (a) and (b) correspond to Case 1,
$q(z)=q_0e^{-2\gamma z}$, showing a controlled 15\%
increase in field amplitude and 35~dB additive white
Gaussian noise (AWGN), respectively. Panels (c) and (d)
present the corresponding spectral distributions for
Case 2, $q(z)=q_0e^{2\gamma z}$.
The spectra are obtained by Fourier transforming the
complex analytical fields, including their
propagation-dependent quadratic temporal phase.
The spectral intensities are displayed in decibels
relative to a common reference, allowing direct comparison
between the two nonlinear configurations.
The physical parameters are
$p=0.0553713~\mathrm{ps^2/m}$,
$q_0=0.006794~\mathrm{W^{-1}m^{-1}}$,
$t_0=1~\mathrm{ps}$,
$t_c=0.01~\mathrm{ps}$,
$c_0=-0.03~\mathrm{ps^{-2}}$,
$L_{\mathrm{D}}=9.03~\mathrm{m}$,
and $\gamma=0.00398355~\mathrm{m^{-1}}$.
The propagation interval is
$0\leq z\leq 2L_{\mathrm{D}}$.}
\label{fig:sech_spectral_evolution}
\end{figure}

The spectral evolution of the sech-type solitary waves under exponentially decreasing and increasing nonlinearity is investigated using the Fourier transform of the complex analytical field, incorporating the propagation-dependent quadratic temporal phase. Figure~\ref{fig:sech_spectral_evolution} presents the corresponding frequency-domain distributions under a controlled 15\% field-amplitude perturbation and 35~dB additive white Gaussian noise (AWGN). Panels (a) and (b) represent Case 1, characterised by exponentially decreasing nonlinearity, whereas panels (c) and (d) correspond to Case 2, involving exponentially increasing nonlinearity. For both configurations, the analytical solutions predict a gradual increase in spectral bandwidth with propagation distance, consistent with the temporal compression arising from the negative product $c_0p$. The corresponding reduction in pulse width leads to a redistribution of spectral intensity over a broader range of frequency components. The two cases exhibit identical normalised spectral-width evolution because they share the same temporal width and chirp functions. However, their absolute spectral intensities differ owing to the respective exponential field-amplitude factors for both cases. The spectral intensities are expressed in decibels
relative to a common reference, with a shared vertical
colour bar used to facilitate direct comparison of the
spectral distributions across all four panels. The colour scale represents relative spectral intensity
in decibels (dB), where 0, $-10$, $-20$, $-30$ and
$-40$~dB correspond to 100\%, 10\%, 1\%, 0.1\% and
0.01\% of the reference spectral intensity, respectively.

Under the controlled 15\% field-amplitude perturbation, the spectral intensity increases by 32.25\% without altering the spectral bandwidth or the overall spectral shape. In contrast, the 35~dB AWGN perturbation introduces random fluctuations and a low-level spectral noise background, while the principal spectral distribution remains identifiable. The apparent extension of the noisy spectral background should not be interpreted as physical spectral broadening of the underlying solitary wave. These results provide complementary frequency-domain information to the temporal intensity analysis, demonstrating how the prescribed analytical waveforms respond to amplitude scaling and additive noise.



\begin{figure}[H]
\myfigure
\centering
   \includegraphics[scale=0.5]{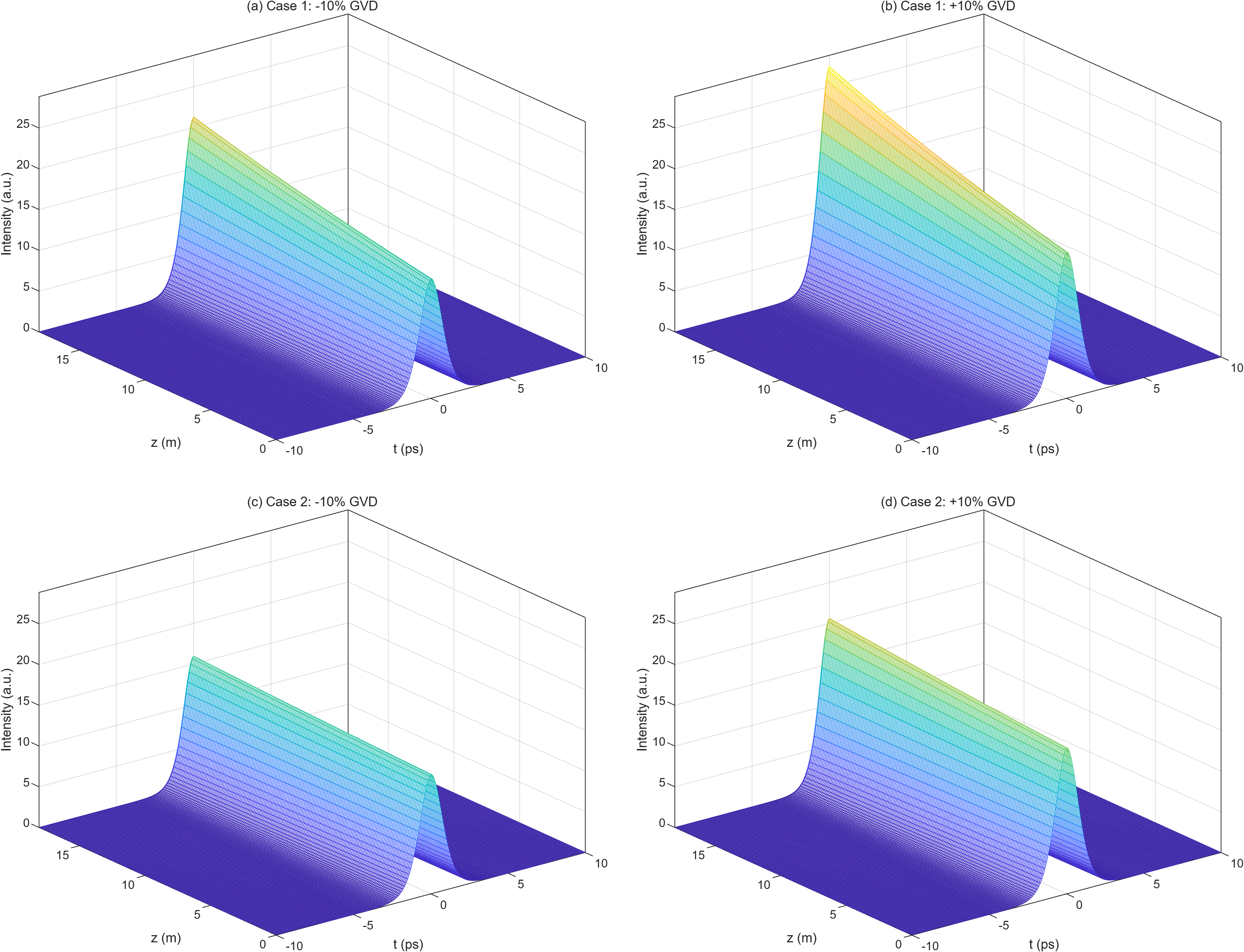}

\caption{GVD-parameter sensitivity analysis of the
sech-type solitary-wave solutions obtained through
direct computational evaluation of the analytical
expressions under $\pm 10\%$ variations in the
nominal group-velocity dispersion coefficient.
Panels (a) and (b) correspond to Case 1 with
$-10\%$ and $+10\%$ GVD variations, respectively,
while panels (c) and (d) present the corresponding
variations for Case 2. The physical parameters are
$p=0.0553713~\mathrm{ps^2/m}$,
$q_0=0.006794~\mathrm{W^{-1}m^{-1}}$,
$t_0=1~\mathrm{ps}$,
$t_c=0.01~\mathrm{ps}$,
$a_0=0.03$,
$c_0=-0.03~\mathrm{ps^{-2}}$,
$L_D=9.03~\mathrm{m}$,
$\gamma=0.00398355~\mathrm{m^{-1}}$,
and $z=2L_D$.}
\label{StructuralPlot}
\end{figure}

The sensitivity of the sech-type solitary-wave
solutions to variations in the GVD coefficient
is further illustrated in Fig.~\ref{StructuralPlot}.
The analytical expressions are evaluated using
dispersion coefficients of $0.9p_0$ and $1.1p_0$,
where $p_0$ is the nominal dispersion coefficient,
for both nonlinearity configurations. These
calculations characterise analytical parameter
sensitivity rather than numerical propagation
under a perturbed GVD coefficient.

The perturbation levels adopted in this study were
selected as representative sensitivity-test parameters
rather than experimentally established operating
tolerances for a specific optical fibre system.
A 15\% field-amplitude perturbation was introduced
to examine the response of the analytical waveforms
to a moderate, controlled change in input amplitude,
while a signal-to-noise ratio (SNR) of 35~dB was
used to assess their sensitivity to relatively weak
additive white Gaussian noise (AWGN). In addition,
variations of up to $\pm 10\%$ in the group-velocity
dispersion (GVD) coefficient were considered to
evaluate the dependence of the analytical pulse
characteristics on bounded dispersion-parameter
changes. These perturbation levels provide a
consistent basis for comparing the two exponential
nonlinearity configurations and should be interpreted
as illustrative sensitivity tests rather than
experimentally validated limits of stable operation.

These results illustrate the sensitivity of the analytical solitary-wave profiles to prescribed amplitude perturbations, additive noise and variations in the GVD coefficient. Although the characteristic localised waveform structure remains identifiable under the investigated conditions, the present calculations do not constitute an independent demonstration of dynamical stability or propagation under departures from the integrability condition.


\subsection{Quantitative assessment of waveform sensitivity}
\label{subsec:sech_robustness}

To supplement the visual comparison of the
sech-type solitary-wave profiles, their response
to prescribed perturbations is quantified using
the relative peak-intensity deviation, relative
full width at half maximum (FWHM) deviation,
and normalised intensity-profile error.
The analysis is restricted to the bright
sech-type family, for which $pq_0>0$.
The parameters are
$p=+0.0553713~\mathrm{ps^2/m}$ and
$q_0=0.006794~\mathrm{W^{-1}m^{-1}}$
for both nonlinearity configurations.
With the initial chirp
$c_0=-0.03~\mathrm{ps^{-2}}$, the
reference field is
\begin{equation}
 A_s(z,t)=\frac{e^{s\gamma z}}{t_0h(z)}
 \sqrt{\frac{2p}{q_0}}
 \operatorname{sech}\!\left(\frac{t-t_c}{t_0h(z)}\right)
 e^{i\phi(z,t)},\qquad h(z)=1+4c_0pz,
 \label{eq:sech_robust_reference}
\end{equation}
where $s=+1$ represents Case 1 (exponentially decreasing nonlinearity)
and $s=-1$ represents Case 2 (exponentially increasing nonlinearity).
The phase $\phi(z,t)$ is the quadratic temporal phase specified in the
analytical solution. The corresponding nonlinearity and gain/loss
coefficients are
$q_s(z)=q_0e^{-2s\gamma z}$ and
$g_s(z)=2c_0p/h(z)-s\gamma$.
The unperturbed intensity $I_0=|A_s|^2$ has peak value and FWHM
\begin{equation}
 I_{0,\mathrm{pk}}(z)=\frac{2p\,e^{2s\gamma z}}{q_0t_0^2h^2(z)},
 \qquad W_{0,\mathrm{FWHM}}(z)
 =2\operatorname{arcosh}(\sqrt{2})\,t_0h(z).
 \label{eq:sech_robust_intensity}
\end{equation}
Because $c_0p<0$, the reference pulse compresses over the investigated
distance. Specifically, at $z=2L_D=18.06~\mathrm{m}$ the width
parameter decreases from $1.000$ to $0.880~\mathrm{ps}$, while
its intensity FWHM decreases from approximately $1.763$ to
$1.551~\mathrm{ps}$, corresponding to a $12.0\%$ reduction.
This compression is common to both cases, whereas their peak-intensity
ratios relative to the input are approximately $1.491$ (Case 1)
and $1.118$ (Case 2).
For a perturbed intensity profile $I_{\mathrm p}(z,t)$, the deviations
relative to $I_0(z,t)$ are defined as

\begin{align}
 \Delta_{\mathrm{pk}}(z)
 &=100\frac{|I_{\mathrm{pk,p}}(z)-I_{0,\mathrm{pk}}(z)|}
 {I_{0,\mathrm{pk}}(z)},\\
 \Delta_W(z)
 &=100\frac{|W_{\mathrm{p,FWHM}}(z)-W_{0,\mathrm{FWHM}}(z)|}
 {W_{0,\mathrm{FWHM}}(z)},
 \label{eq:sech_robust_deviations}
\end{align}
Here, $\Delta_{\mathrm{pk}}(z)$ and $\Delta_W(z)$
represent the relative percentage deviations in
peak intensity and full width at half maximum
(FWHM), respectively. The quantities
$I_{\mathrm{pk},p}(z)$ and $I_{0,\mathrm{pk}}(z)$
denote the perturbed and unperturbed peak
intensities, respectively, while
$W_{p,\mathrm{FWHM}}(z)$ and
$W_{0,\mathrm{FWHM}}(z)$ represent their
corresponding intensity FWHM values.
The subscripts $p$ and $0$ distinguish the
perturbed and reference waveforms, respectively.
The normalised intensity error is defined as
\begin{equation}
 E_I(z)=\left[
 \frac{\displaystyle\int_{-10\,\mathrm{ps}}^{10\,\mathrm{ps}}
 [I_{\mathrm p}(z,t)-I_0(z,t)]^2\,dt}
 {\displaystyle\int_{-10\,\mathrm{ps}}^{10\,\mathrm{ps}}
 I_0^2(z,t)\,dt}
 \right]^{1/2}.
 \label{eq:sech_robust_error}
\end{equation}
The integrals are evaluated numerically on a temporal grid with spacing
$0.1~\mathrm{ps}$. The FWHM is obtained from linearly interpolated
crossings of the half-maximum intensity level. For the uniform
field-amplitude scaling $A_{\mathrm p}(z,t)=1.15A_s(z,t)$,
$I_{\mathrm p}=1.3225I_0$ exactly, implying
$\Delta_{\mathrm{pk}}=32.25\%$, $\Delta_W=0$, and
$E_I=0.3225$ at every distance, independently of the nonlinearity case.
These values follow algebraically from the prescribed scaling and do not
represent the dynamical response to a disturbed initial condition.

For the 35~dB AWGN comparison, zero-mean circular
complex Gaussian noise is added independently to the exact analytical field at each propagation distance, rather than being applied solely to the
initial waveform and subsequently propagated through the governing NLSE. The mean noise power
is obtained by dividing the mean field power at each distance by $10^{35/10}$, thereby maintaining
a prescribed SNR of 35~dB. The intensity metrics are evaluated over 200 independent noise realisations and reported as the sample mean $\pm$ sample
standard deviation at $z=2L_D$.
Table~\ref{tab1} summarises these results. For the resulting noise ensemble, the mean peak-intensity and FWHM deviations at the output remain below $0.6\%$ for both configurations, while the mean normalised intensity-profile errors are approximately $0.009$. The small differences between the two cases reflect finite-sample noise fluctuations, since the analytical fields differ only by a
distance-dependent scalar amplitude factor and their relative noise statistics are expected to be equivalent under the same prescribed SNR. Accordingly, these results quantify the sensitivity of the analytical waveforms to independently applied stochastic perturbations rather than the dynamical propagation or accumulation of noise.

\begin{table}[H]
\centering

\caption{Quantitative sensitivity of the
sech-type solitary wave at
$z=2L_D=18.06~\mathrm{m}$ under prescribed perturbations.}
\label{tab1}

\small
\begin{tabular}{llccc}
\toprule
Nonlinearity & Perturbation &
$\Delta_{\mathrm{pk}}$ (\%) &
$\Delta_W$ (\%) & $E_I$\\

\midrule

Decreasing & 15\% amplitude &
32.25 & 0.00 & 0.3225\\

Decreasing & 35 dB AWGN &
$0.479\pm0.368$ &
$0.529\pm0.389$ &
$0.00907\pm0.00117$\\

Increasing & 15\% amplitude &
32.25 & 0.00 & 0.3225\\

Increasing & 35 dB AWGN &
$0.528\pm0.386$ &
$0.569\pm0.401$ &
$0.00885\pm0.00116$\\

\bottomrule
\end{tabular}

\end{table}

\begin{figure}[H]
\centering
\includegraphics[width=\linewidth]{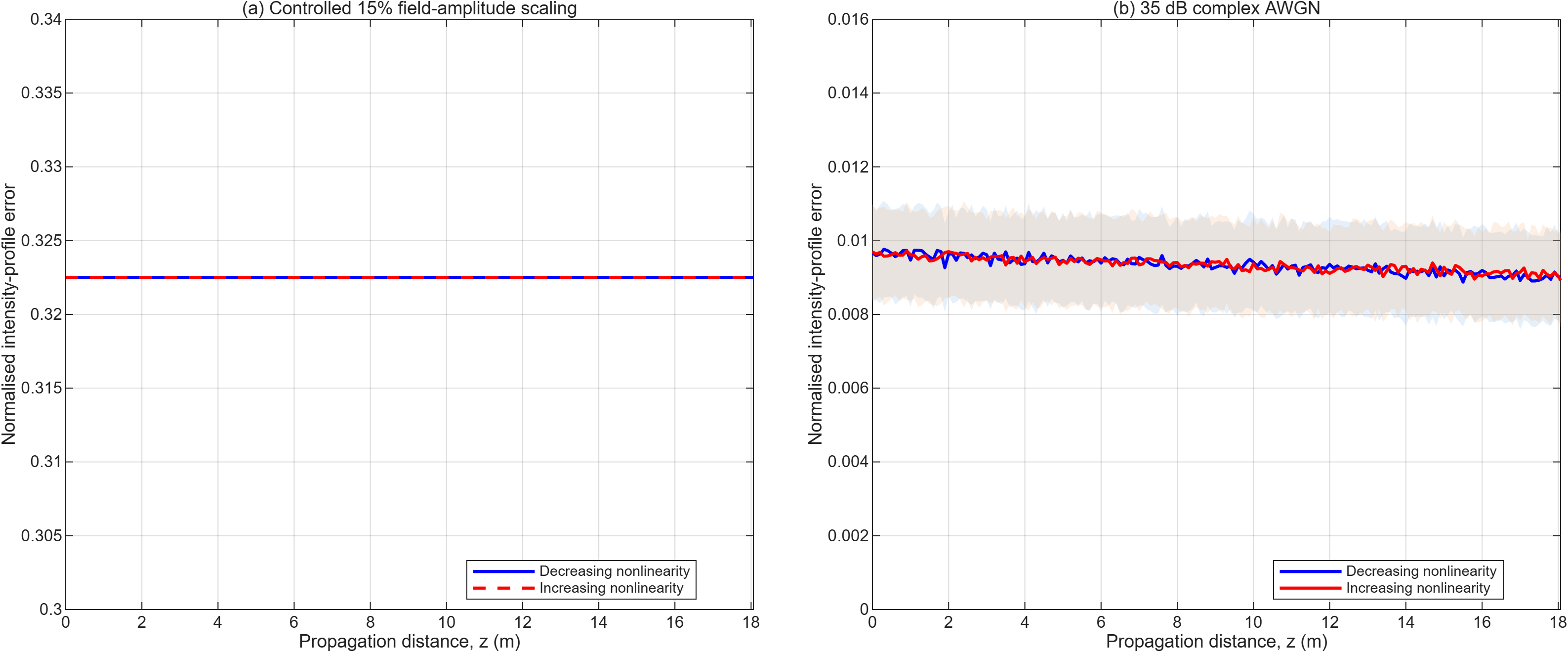}
\caption{Normalised intensity-profile error of the sech-type analytical
waveforms versus propagation distance under exponentially decreasing
and increasing nonlinearity. (a) Exact error under uniform 15\% field-amplitude
scaling. (b) Ensemble-averaged error under 35~dB circular complex AWGN;
shaded regions indicate $\pm1$ sample standard deviation over
200 independent noise realisations. The parameters are
$p=+0.0553713~\mathrm{ps^2/m}$, $c_0=-0.03~\mathrm{ps^{-2}}$,
$q_0=0.006794~\mathrm{W^{-1}m^{-1}}$, $t_0=1~\mathrm{ps}$,
$t_c=0.01~\mathrm{ps}$, $L_D=9.03~\mathrm{m}$,
and $\gamma=0.00398355~\mathrm{m^{-1}}$.}
\label{fig:sech_robustness_updated}
\end{figure}

 \noindent Figure~\ref{fig:sech_robustness_updated} shows the corresponding
normalised intensity-error evolution. Panel (a) verifies the constant
error under uniform amplitude scaling, whereas panel (b) displays the
ensemble-averaged error under AWGN with shaded $\pm1$ standard-deviation
bands. These results quantify the sensitivity of the prescribed analytical
profiles to amplitude scaling and added noise. 

\section{Conclusion}

In this work, families of exact solitary-wave solutions
have been derived for gain-managed optical fibres with
longitudinally varying nonlinearity and constant
group-velocity dispersion (GVD). By applying an established
integrability condition to the generalised nonlinear
Schr\"odinger equation (NLSE), exponentially decreasing
and increasing nonlinear coefficients have been considered
together with their corresponding gain profiles.
The resulting analytical solutions demonstrate how the
combined management of dispersion, nonlinearity, gain
and initial chirp governs the evolution of solitary-wave
amplitude, temporal width and phase. The analysis establishes that the temporal width is
controlled by a chirp-dependent scaling factor, while
the temporal phase retains its quadratic dependence
on time, with a propagation-dependent chirp coefficient. Although the chirp coefficient varies
with propagation distance, the instantaneous-frequency
shift remains linear in time. In particular, the
selection of positive GVD and negative initial chirp
for the bright sech-type solitary wave produces
temporal compression, with an approximately 12\%
reduction in pulse width over the investigated
propagation interval. The exponentially decreasing
and increasing nonlinearity configurations exhibit
distinct peak-intensity evolutions despite sharing
the same analytical width and chirp dynamics.

The analytical investigation has been complemented
by computational analyses of spatiotemporal intensity
distributions and spectral evolution. The frequency-domain analysis incorporates the propagation-dependent quadratic
phase and provides further insight into the relationship
between temporal compression and spectral behaviour.
Quantitative waveform sensitivity has also been
assessed under a controlled 15\% field-amplitude
perturbation and 35~dB additive white Gaussian
noise (AWGN), using direct computational evaluation
of the analytical solutions rather than numerical
propagation of perturbed initial conditions.

Using peak-intensity deviations,
full-width-at-half-maximum (FWHM) deviations and
normalised intensity-profile errors, the analysis
demonstrates that uniform amplitude scaling preserves
the pulse width while increasing the intensity by
32.25\%. The statistical evaluation of AWGN over
200 independent realisations further characterises
the sensitivity of the localised waveforms to
stochastic fluctuations. Additional GVD-variation
calculations illustrate the dependence of the
analytical pulse characteristics on dispersion-parameter
deviations.

These findings provide a theoretical foundation
for understanding solitary-wave evolution in
optical fibres with engineered gain and
nonlinearity, offering insights into the control
of temporal and spectral pulse characteristics
and establishing a basis for further numerical
and experimental investigations of gain-managed
nonlinear optical fibre systems.

\bibliographystyle{unsrt}
\bibliography{references}

\end{document}